\documentclass[sigconf,nonacm,screen,pbalance]{acmart}

\newcommand{\Enc}{\mathsf{Enc}}
\usepackage{placeins}
\begin{document}

\title[Private Vector Search for Cloud-Native Databases]{Private Vector Search for Cloud-Native Databases}
\author{Rahul Rampure}
\affiliation{%
  \institution{University of Massachusetts Amherst}
  \city{Amherst}
  \state{MA}
  \country{USA}}
\email{rrampure@umass.edu}

\author{Aryan Mondal}
\affiliation{%
  \institution{University of Massachusetts Amherst}
  \city{Amherst}
  \state{MA}
  \country{USA}}
\email{aryanmondal@umass.edu}

\renewcommand{\shortauthors}{Rampure and Mondal}

\begin{abstract}
Cloud-native databases separate compute from storage so that each can scale independently, and vector databases
have adopted the same architecture for embedding search. When the two sides belong to mutually distrusting parties,
the server holding the corpus must not learn the query, and the client must learn nothing beyond the results of
its search. Private nearest neighbor search algorithms provide these guarantees, but they have been studied as
standalone cryptographic protocols rather than as part of a database system, and they remain too costly for
practical deployment. We describe the design and implementation of a vector database in which every
search runs as a secure two-party computation between the client and the server. We also propose a locality-aware data layout, computed when the index is
built, which reduces the server's per-query computation by nearly 50\% relative to the baseline on two standard
benchmarks, with a relative loss of about 3.5\% in recall@10.
\end{abstract}

\keywords{private nearest neighbor search, private information retrieval, secure two-party computation,
vector databases, compute--storage separation}

\maketitle
\hypersetup{
  pdftitle={Private Vector Search for Cloud-Native Databases}}
\pdfinfo{/Author (Rahul Rampure, Aryan Mondal)
  /Keywords (private nearest neighbor search, private information retrieval, secure two-party computation, vector databases, compute-storage separation)}

\section{Introduction}

It is now common practice in the cloud to decouple storage from computation. Snowflake~\cite{snowflake} and
Aurora~\cite{aurora} keep all data in a general-purpose storage service and scale out a fleet of machines to process
queries over it, and many cloud vector databases such as Milvus~\cite{milvus} do the same for embedding search. All
of these assume that a single party controls both storage and compute, which for vectors is often undesirable. Not
only could the corpus hold sensitive or regulated data (for example, source documents for retrieval-augmented
generation, faces or medical scans), but it has also been shown that an input can be reconstructed from its query
embedding~\cite{morris}. Typically the \emph{server} would maintain the vectors and the index, with \emph{clients}
wishing to issue similarity searches against it. If the two belong to mutually distrusting parties, everything passing
between them must cross a \emph{trust boundary}.

There are a number of two-party protocols for privately searching a database of vectors held by another party, so
that neither the query nor any vector it touches is disclosed to the server. Only the identifiers of the top-$k$
matches are returned, and the client can then fetch the associated documents with private information retrieval
(PIR)~\cite{cgks,ko97}, as in private document retrieval~\cite{coeus}. None of these protocols provides a way to
store and update the database, and all of them incur enough overhead per query to limit practical deployment.
Here we propose a design for a cloud-native vector database that runs such a protocol inside a full database system, providing mutual privacy across the trust boundary.
Building on the protocol of Panther~\cite{panther}, we introduce an optimization at
indexing time that does not relax its security assumptions. It allows the server to do nearly 50\% less work per
query, for a relative loss of about 3.5\% in recall@10 on the SIFT-1M and Deep1B-1M datasets. We release our
implementation at \url{https://github.com/CascadingRadium/Caracal}.

\section{Related Work}%
\label{sec:related}

A common theme in cloud databases is the separation of computation and storage, which lets each be scaled
independently and takes advantage of inexpensive object stores. The price is that much more data has to be sent
across the network. PushdownDB~\cite{pushdowndb} alleviates this by pushing as many query operators as possible
(filters, projections and aggregations) down to the storage layer, which reveals almost everything about the query
and the data it touches to the storage server. This is acceptable if one party operates both layers, but previous
work that lets separate parties operate each layer has sacrificed either query pushdown or the confidentiality of
data and queries. Oblivious RAM (ORAM)~\cite{goldreichostrovsky,pathoram} hides which block is accessed by
re-encrypting and moving blocks on every access, for only a polylogarithmic overhead, but it restricts the server to
plain storage. Compass~\cite{compass} uses ORAM in this way for private semantic search over a remote database, so
all matching is done by the client after it retrieves the candidate vectors. Encrypted databases such as
CryptDB~\cite{cryptdb} instead evaluate SQL directly over encrypted values, although generally with leakage of at
least some query structure and access pattern. PIR~\cite{cgks} avoids both problems, since the server itself computes the answer to a request yet learns nothing about which record was read, and homomorphic encryption (HE) makes single-server PIR practical for millions of records~\cite{sealpir}.
PIR is of no direct use for vector search, however, because it requires the desired records to be known in advance.

Exactly matching a high-dimensional query against all records takes close to linear time, so most systems use an approximate nearest neighbor (ANN) index to quickly retrieve a subset of records expected to contain most of the $k$ nearest neighbors, at a small
cost in recall. Locality-sensitive hashing (LSH)~\cite{lsh} hashes vectors so that similar ones fall in the same
bucket with high probability, and HNSW~\cite{hnsw} follows edges in a graph of nearby vectors toward the query. The
inverted file (IVF)~\cite{faiss} divides the database into clusters around $k$-means centroids and scans only the
clusters with the closest centroids. Most private approaches use IVF, since all clusters to be scanned can be
determined up front, whereas every hop of a graph traversal would require a separate private access.

These private protocols differ in which side of the trust boundary they protect, and in what they pay for it. Tiptoe~\cite{tiptoe}, Wally~\cite{wally} and Pacmann~\cite{pacmann} all protect the query only, using HE or PIR, and
reveal database contents to the client, which rules them out when the corpus itself is confidential.
Preco~\cite{preco} achieves sublinear communication at the expense of two non-colluding servers, each holding a full
copy of the database. SANNS~\cite{sanns} targets the case of one server and one client, combining HE and garbled
circuits with a distributed ORAM~\cite{floram} at a large cost in communication. Panther~\cite{panther} replaces
that ORAM with batch PIR and cuts communication by roughly an order of magnitude, but the PIR then makes up most of the server's computation. None of these systems includes an underlying storage layer or supports
updates.

\begin{figure}[t]
  \centering
  \includegraphics{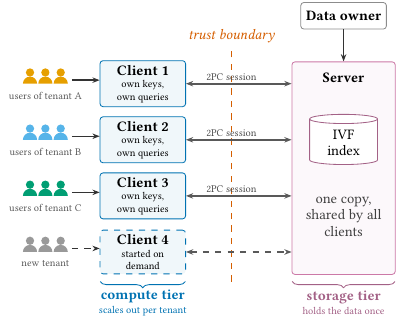}
  \caption{Clients, the shared server and the data owner.}
  \Description{Four clients, one started on demand, each hold a 2PC session across the trust
  boundary with a single server that keeps one copy of the IVF index, shared by all clients.
  The data owner updates the server.}%
  \label{fig:arch}
\end{figure}

\section{Methodology}%
\label{sec:method}

The corpus and one or more indexes over it reside on the \emph{server}, which provides an admin REST API\@. Through
it the \emph{data owner} creates indexes, ingests, updates and deletes vectors, and requests rebuilds. The
\emph{client} holds the secret keys and provides a query REST API to its users, who submit queries and get back the
identifiers of the nearest vectors. The client is thus an agent for its users and the server an agent for the data
owner, and for each query the two cooperate in a secure two-party computation (2PC) \emph{protocol} to evaluate the
search. Each party's input remains hidden from the other, with only the resulting identifiers revealed, which gives
mutual privacy of the user's query and the data owner's corpus. Figure~\ref{fig:arch} shows the resulting trust
boundary between the clients, forming the \emph{compute tier}, and the server, forming the \emph{storage tier}.

A client communicates with the server over a \emph{session}, a single long-lived streaming RPC~\cite{brpc} that
carries every protocol message. Establishing a session requires a one-time setup, in which the client creates its
encryption keys and sends only the public ones to the server, which can then compute on the client's ciphertexts but cannot decrypt them. Both parties also generate at this point the correlated randomness that
later protocol steps consume. Once established, the session serves all subsequent queries from the client, which
may break off the connection at any point, and closing the session releases its resources at both ends. Between
sessions the server keeps only its index files and the corpus, and clients keep no state at all, so they may be
added, removed and restarted at will. The number of clients, and their processing capacity, is therefore
independent of corpus size. For very large corpora the storage tier can scale out in the same way, by dividing an
index into several smaller indexes on separate servers. The clients need no change, and simply issue each query to
every index.

\begin{figure}[t]
  \centering
  \includegraphics{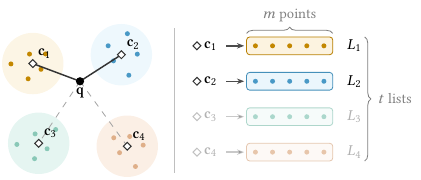}
  \caption{An IVF index probing $u = 2$ of its $t = 4$ lists.}%
  \Description{Left, four clusters with centroids c1 to c4 and a query q joined to the
  two nearest centroids. Right, the inverted lists L1 to L4, with L3 and L4 faded.}%
  \label{fig:ivf}
\end{figure}

The server rebuilds its index periodically as the data owner ingests vectors, and each rebuild organizes the corpus as an IVF index (Figure~\ref{fig:ivf}). To build it, the server groups the $n$ vectors into $t$ clusters with balanced $k$-means~\cite{lloyd,spann}, so that no cluster holds more than $\lceil n/t \rceil$ vectors. Cluster $j$ has centroid $c_j$, and its vectors, the
\emph{points} of the cluster, are stored as an \emph{inverted list} $L_j$. All points are scalar-quantized to 8 bits
per coordinate~\cite{faisslib}, with the squared L2 norm and identifier stored alongside. Dummy points pad every
list to the common length $m = \lceil n/t \rceil$, hiding anything that could be inferred from list lengths.

\begin{figure}[t]
  \centering
  \includegraphics[height=93.63pt]{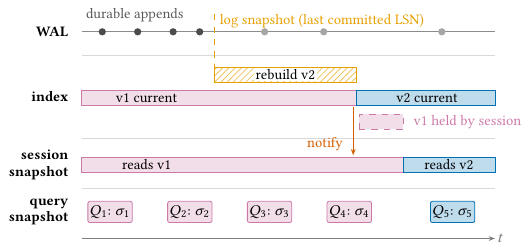}
  \caption{Log, session and query snapshots.}
  \Description{Timeline of admin operations, index versions v1 and v2, and session queries Q1 to Q5 with a re-key after a rebuild.}%
\label{fig:storage}
\end{figure}

Ingesting vectors and rebuilding indexes happen entirely in the storage tier, so persistence and versioning stay invisible to the clients. Each index follows the log-structured merge (LSM) pattern~\cite{lsm}, and
Figure~\ref{fig:storage} traces one rebuild through the log, session and query snapshots. Inserts, updates and deletes are appended to a write-ahead log (WAL) and committed once durable (top lane). They are not applied
to the existing index in place, since this could alter lists being read by in-flight queries. To rebuild, the
server takes a \emph{log snapshot} of all commits up to that point, replays every insert, update and delete, and
builds an index over the live vectors (\emph{rebuild v2} in the figure), which it installs atomically as a new
version. Later commits keep being appended to the log and are applied during the next rebuild.

When a client opens a session to the server, the session pins one installed index version as its \emph{session snapshot}, which gives it snapshot isolation without locks. When a new version (v2) becomes available, the server informs all open sessions. Each such session finishes its in-flight queries on v1 and then sends its keys again to move to v2 without reconnecting, and v1 is
deleted once no session uses it. During each query $Q_i$ a further \emph{query snapshot} is taken, a fresh random
permutation $\sigma_i$ of all list labels drawn in step~1 of the protocol (bottom lane), and it is discarded with
every value derived from it when the query ends. Each installed version is one immutable file holding all padded
lists in the form the protocol reads directly, and the server caches as much of it as possible in a buffer pool as
queries access it. Session snapshots point only to an installed version and query snapshots only to a relabeling
$\sigma_i$, so all of them share the cached pages with no further duplication. In the same way, a rebuild reads the
log in place and queries reach the index only through the buffer pool. Neither the log nor any index version needs
to be fully memory-resident, and ingest and rebuilds never stall or restart a client.

The search has three stages, comparing $q$ with the $t$ centroids, selecting and reading (\emph{probing}) the $u$
closest lists, and comparing $q$ with all their points to return the $k$ closest. In each stage the client must
conceal $q$ and the server the corpus points.

\begin{figure}[t]
  \centering
  \includegraphics[scale=0.8846]{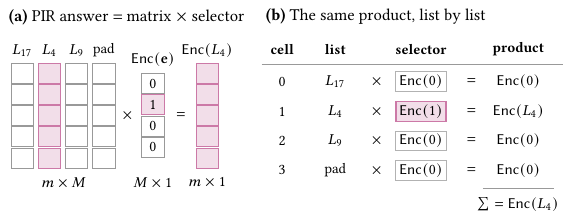}
  \caption{PIR as a matrix-vector product ($B = 1$).}%
  \Description{Left, a bucket of four padded lists as matrix columns multiplied by an encrypted one-hot
  selector, giving an encryption of list L4. Right, the same product row by row, where only L4 is multiplied
  by an encryption of one.}%
  \label{fig:pir}
\end{figure}

Private information retrieval (PIR)~\cite{cgks,ko97} lets a client read a single element of a server's database without revealing which one. The database here consists of the $t$ padded lists, each the concatenation of its $m$
quantized points, so PIR lets the client fetch any list $L_j$ without disclosing $j$. In its simplest
single-server form, the client builds a \emph{selector}, a vector with 1 at the position of the wanted list and 0 elsewhere, and encrypts it with HE~\cite{sealpir}, which lets the server compute on ciphertexts without decrypting
them. The server multiplies the encrypted selector by a matrix holding the padded inverted lists as columns
(Figure~\ref{fig:pir}) and returns the product, an encryption of the wanted list. Every list in the database must be used in computing this product, since skipping any would reveal that it was not chosen.

Retrieving $u$ lists with $u$ separate PIR requests would be inefficient, because it would read the whole database
$u$ times. \emph{Batch PIR}~\cite{sealpir} groups the $t$ lists into $B$ sets, or \emph{buckets}, of $M$ lists each,
where $B$ is typically somewhat greater than $u$. A bucket simply records the identifiers of the lists it covers,
with no data duplicated. The client chooses a different bucket for each of its $u$ lists and sends one selector per
bucket, selecting a padding cell in every bucket it does not need, and the server multiplies each selector by a
matrix of that bucket's lists only. The number and size of the buckets determine both the server's computation and
whether all $u$ lists can be retrieved, and Section~\ref{sec:coloring} considers them in detail.

Both parties are assumed to be semi-honest, that is, they follow the prescribed protocol but try to deduce
additional information from what they see. They are computationally bounded, and at most one of them is corrupted.
Both know the public parameters, namely the database and list sizes, $u$, $k$, the number of buckets $B$ and their
size $M$, and the encryption parameters. Beyond these, the client learns only the resulting identifiers, and the
server learns nothing about $q$, the selected lists or the results. Like prior work~\cite{sanns,panther}, we ignore
whatever may be deduced from the returned results, as well as attacks over the network, which TLS prevents.

\subsection{Query protocol}%
\label{sec:protocol}

\begin{figure*}[t]
  \includegraphics[width=\textwidth]{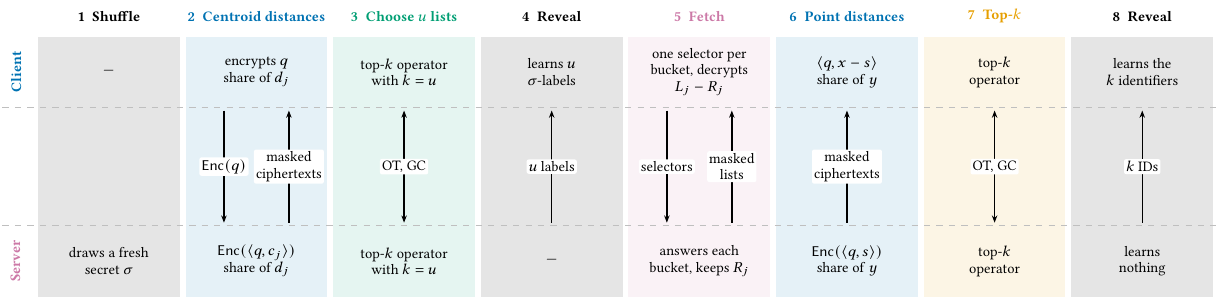}
  \caption{Private query pipeline.}
  \Description{Eight-column swimlane diagram of the private query protocol between client and server.}%
\label{fig:pipeline}
\end{figure*}

The protocol performs the three stages of IVF search in eight steps (Figure~\ref{fig:pipeline}). Steps~1 to~4 find
the distances to all centroids and select the $u$ closest lists, step~5 fetches these lists with PIR, and steps~6
to~8 compute the $k$ closest points among them. The only difference from Panther~\cite{panther} is the bucket layout
used in step~5, where our coloring layout makes a single pass over the database rather than about three
(Section~\ref{sec:coloring}).

\emph{1.~Shuffle.} On receipt of each query, the server chooses a fresh, uniformly random permutation $\sigma$ of the
$t$ list labels and keeps it secret. All subsequent steps refer to the lists in this permuted order, and it is this
step that makes the disclosure of the selected lists in step~4 safe.


\emph{2.~Centroid distances.} The client quantizes $q$, encrypts it with BFV~\cite{fv} and sends $\Enc(q)$ to the
server, which evaluates $\Enc(\langle q,c_j\rangle)$ for every centroid $c_j$, again in $\sigma$ order. The server
then applies the homomorphic-to-additive (H2A) conversion, choosing a uniformly random mask $r_j$ and sending back
$\Enc(\langle q,c_j\rangle - r_j)$, which the client decrypts. Both parties multiply their values by $-2$ and add
the squared norm they know in plaintext, so the client has $\lVert q\rVert^2 - 2\langle q,c_j\rangle + 2r_j$ and
the server has $\lVert c_j\rVert^2 - 2r_j$. Each of these looks random on its own, but the two sum to
$d_j = \lVert q-c_j\rVert^2$. Both parties must remain unaware of $d_j$, since $q$ is secret from the server and
$d_j$ would tell the client something about how the server partitioned its corpus.

\emph{3.~Choose $u$ lists.} With every distance held as two shares, both parties have to take part in identifying
the $u$ smallest. They do so with a top-$k$ operator, where $k = u$, built as a garbled circuit (GC)~\cite{yao} of
pairwise comparisons, each of which runs through oblivious transfer (OT)~\cite{egl}. Neither party learns any
individual distance, and step~7 reuses the same operator on the fetched points.

\emph{4.~Reveal.} The operator reveals the indices of the selected lists, that is, their $\sigma$-labels, to the
client only, which needs them to form its PIR requests. The labels carry no information about the true lists,
because $\sigma$ is chosen uniformly at random for each query and never shown to the client. If the true labels were
disclosed instead, the client could learn much about the server's centroids over many queries.

\emph{5.~Fetch.} Using batch PIR on the buckets of Section~\ref{sec:coloring}, the client fetches the contents of
the selected lists. The server translates each $\sigma$-label to the real list number to compute its answer, and
masks each encrypted list $\Enc(L_j)$ with a uniformly random $R_j$ that it keeps, much as in step~2. Upon decryption the client obtains only $L_j - R_j$, so it never sees the points themselves, and the server learns nothing beyond the encrypted selectors.

\emph{6.~Point distances.} Each point of list $L_j$ is stored as a vector $x$ together with its squared norm, so the
client holds shares $x - s$ and $\lVert x\rVert^2 - s_0$ for each of the $m$ points, where $s$ and $s_0$ are the
matching parts of $R_j$. The two parties split the inner product as
$\langle q,x\rangle = \langle q,x - s\rangle + \langle q,s\rangle$, of which the client computes the first term
directly. The server computes $\Enc(\langle q,s\rangle)$ from $\Enc(q)$ and applies H2A with a fresh mask $r$,
leaving the client with $\langle q,x\rangle - r$ and the server with $r$. Each share is again multiplied by $-2$ and
the known part of the norms added, so the client holds
$\lVert q\rVert^2 - 2\langle q,x\rangle + 2r + \lVert x\rVert^2 - s_0$ and the server $s_0 - 2r$, which are shares
of $y = \lVert q-x\rVert^2$. Padding points carry the maximum squared norm and hence always rank last.

\emph{7.~Top-$k$.} The top-$k$ operator of step~3 takes the shares of $y$ and the identifiers of all fetched
points, and selects the identifiers of the $k$ smallest values of $y$.

\emph{8.~Reveal.} The selected identifiers are revealed to the client only, which passes them on to the user. All
other information transmitted is a ciphertext, a share, a GC label or an OT message, so the parties learn nothing beyond the public parameters and what steps~4 and~8 reveal.

\subsection{Bucket layout}%
\label{sec:coloring}

The protocol above fetches the client's $u$ lists in step~5 with batch PIR, and in the baseline the lists are placed in the $B$ buckets by cuckoo hashing~\cite{cuckoo}, the standard layout for batch PIR, which we call the \emph{cuckoo layout}. Three independent public hash
functions give each list three possible buckets, and the client chooses one of the three for each of its $u$ lists
so that no bucket is chosen twice (Figure~\ref{fig:layouts}a). Provided that $B = \epsilon u$ for some constant
$\epsilon > 1$, all lists can be placed in this way, and at the probe counts we use $\epsilon$ is about 1.3, giving
$B = 239$ when $u = 183$. Each list is stored only once on disk, but the server must still read all $M$ lists in a bucket to compute its answer for that bucket, since any list it skipped would be revealed as unchosen. Each list therefore appears in the answers for
all three of its buckets, and the server reads the whole database about three times per query, where a single pass
would do.

It would be more efficient to assign each list to only one bucket, so that the server reads the entire database
once, and we propose the \emph{coloring layout} to do exactly this (Figure~\ref{fig:layouts}b). With each list in a single bucket, two or more of the client's lists may now fall into the same bucket. Every bucket receives exactly one selector, and a second one would show the server that the bucket holds more than one wanted list, so the client can fetch only one of them and loses any true neighbors in the others. For arbitrary sets of lists some loss of this kind is inevitable, but
the lists requested for a query $q$ are not arbitrary, being the $u$ lists whose centroids lie nearest to $q$, and
their centroids therefore lie close to each other. The coloring layout spreads lists with nearby centroids over different buckets, so that most of a query's lists land in different buckets. When two or more do share a bucket, only the
highest-ranked of them is retrieved (the crossed-out list in Figure~\ref{fig:layouts}b), and ideally the lists lost
in this way should be as unimportant as possible.

Keeping such drops rare requires knowing in advance which lists are likely to be probed together. If $\mathcal C$
denotes the set of $u$ centroids closest to $q$, then for any $c_i \in \mathcal C$ most of the centroids closest to
$c_i$ also lie in $\mathcal C$, since nearby points tend to share their nearest neighbors~\cite{nndescent}.
\begin{figure}[b]
  \centering\includegraphics{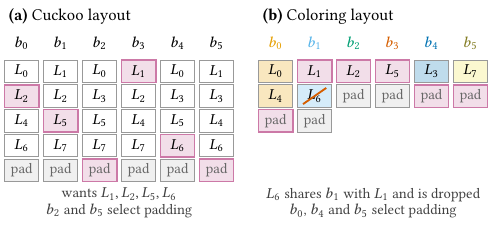}
  \caption{Batch PIR bucket layouts.}
  \Description{Two panels: a cuckoo bucket layout with each list in three buckets, and a coloring layout with
  each list in one bucket.}%
\label{fig:layouts}
\end{figure}
Knowing only the centroids, the server can therefore identify the lists $\mathcal C$ likely to be probed by any query
close to a centroid $c_i$. It precomputes the \emph{kNN graph of the centroids} and forms rows
$R_i = (i, \mathrm{nn}_1(i), \ldots, \mathrm{nn}_{B-1}(i))$, holding $c_i$ and its $B-1$ nearest neighbor centroids.
With $B \ge u$, each row $R_i$ is likely to contain most of $\mathcal C$ for a query close to $c_i$, so every row is
a set of lists that one query may probe together, all of which should ideally sit in different buckets.

We model this as a graph coloring problem in which each list is a node and each bucket a color, and look for a coloring whose rows are as close as possible to \emph{rainbow}, that is, with all their lists in different colors, so that they lose nothing. The coloring layout uses the same
$B = \epsilon u$ buckets as the cuckoo layout, and every bucket holds a fixed, public number of lists, so that the
shape of the layout reveals nothing. We thus require a balanced coloring $\chi$ minimizing
\begin{equation}
  \mathrm{cost}(\chi) = \sum_{i=1}^{t} \sum_{0 \le p < r < B} \mathbb{I}\bigl[\chi(R_i[p]) = \chi(R_i[r])\bigr]\, f(p)\, f(r),
  \label{eq:cost}
\end{equation}
the sum, over all pairs of same-colored lists in each row, of a weight that depends on their positions in the row.
We set $f(p) = 1/\ln(p+2)$, since a clash between a query's first and second lists loses a near list, while a clash between its 150th and 180th lists loses one that rarely holds a true neighbor. Any individual row can be made rainbow, but the rows share many lists (especially for
high-dimensional data), so in general not all rows can be rainbow at once. Minimizing~(\ref{eq:cost}) is a balanced
maximum $B$-cut on the weighted graph of lists that share rows, which is known to be NP-hard~\cite{maxkcut}.
Figure~\ref{fig:coloring} shows a small coloring layout in which the six lists nearest a query all get different
colors.

In practice we start with a greedy coloring, placing first the list that appears in the most rows into the non-full
bucket where it adds the least cost~(\ref{eq:cost}) against the lists already placed in its rows, and so on for the remaining lists. We then run a few rounds of
swaps, exchanging two lists between buckets whenever this lowers the cost, following the swap-based refinement of
Kernighan and Lin~\cite{kl}, so every bucket keeps its public size. The bucket of each list is stored with the index
and only needs to be recomputed on a rebuild.

\begin{figure}[b]
  \centering
  \includegraphics[width=\linewidth]{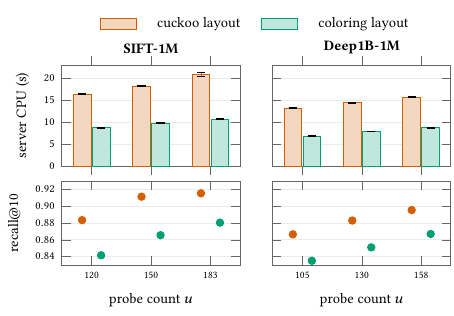}
  \addtocounter{figure}{1}%
  \caption{Recall--computation trade-off.}
  \Description{Paired bars of server CPU per query and paired dots of recall at 10 for the cuckoo layout and the coloring layout, at three probe counts, for SIFT-1M and Deep1B-1M.}%
\label{fig:tradeoff}
\end{figure}

If the coloring layout were fixed, each list would sit in the same bucket for every query, and that bucket would act
as a tag identifying it. Over enough queries the client could then learn the identity of many centroids by watching
the tags of its top lists change. To prevent this, step~1 also randomly permutes, for every query, the buckets among
those of equal size and the lists within each bucket. The client therefore sees a fresh set of buckets for each
query, just as it sees fresh list labels.

\section{Evaluation}%
\label{sec:eval}

\begin{figure}[t]
  \centering\includegraphics[width=0.88\linewidth]{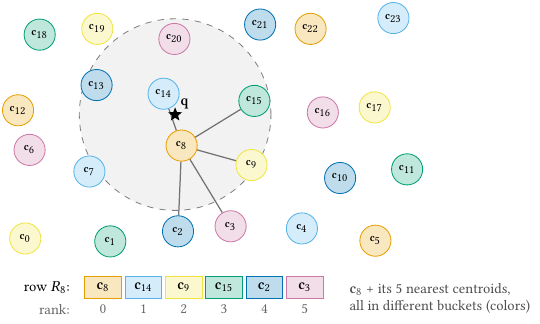}
  \addtocounter{figure}{-2}%
  \caption{Coloring layout on centroids.}
  \Description{Scatter of 24 colored list centroids with a query star whose six nearest centroids have six colors.}%
\label{fig:coloring}
\end{figure}
\addtocounter{figure}{1}%

We would like to know how much server computation the coloring layout saves compared with the cuckoo layout, and at what expense in recall.
We would also like to know how much recall is sacrificed to dropped lists, and how this compares with simpler schemes for
assigning lists to buckets.

\paragraph{Setup}
Datasets are SIFT-1M~\cite{pq} and Deep1B-1M~\cite{deep1b}, both with known exact nearest neighbors. For each layout
we build the index and run 200 consecutive searches with $k = 10$, preceded by one untimed search to warm up caches,
at several probe counts $u$. Both layouts use $B = \epsilon u$ buckets, and all other aspects of the protocol, all
parameters and the software are identical, so the two differ only in how lists are assigned to buckets. For each run
we record the server's CPU time per query (mean and 95\% confidence interval) and the number of instructions it
executes, together with recall@10, the fraction of the true 10 nearest neighbors found by the search. We also record
the total bytes sent by client and server and the mean end-to-end latency, which includes the client's computation.

\begin{table}[b]
  \small
  \setlength{\tabcolsep}{4pt}
  \caption{Query performance and index rebuild time.}%
\label{tab:e2e}
  \begin{tabular}{@{}lrrrr@{}}
    \toprule
    & \multicolumn{2}{c}{SIFT-1M} & \multicolumn{2}{c}{Deep1B-1M} \\
    \cmidrule(lr){2-3}\cmidrule(l){4-5}
    Metric & \shortstack{cuckoo\\layout} & \shortstack{coloring\\layout} & \shortstack{cuckoo\\layout} & \shortstack{coloring\\layout} \\
    \midrule
    Recall@10                 & 0.916  & 0.881  & 0.896  & 0.867  \\
    Server CPU (s)            & $20.9 \pm 0.4$ & $10.7 \pm 0.1$ & $15.7 \pm 0.1$ & $8.8 \pm 0.1$ \\
    Instructions ($10^{9}$)   & 277.5  & 156.5  & 221.6  & 127.4  \\
    Traffic (MB)              & 263.1  & 263.1  & 255.1  & 255.1  \\
    Latency (s)               & 4.59   & 2.83   & 3.52   & 2.37   \\
    Index rebuild (s)         & 20.5   & 27.7   & 13.1   & 20.7   \\
    \bottomrule
  \end{tabular}
\end{table}

\paragraph{Efficiency and accuracy}
Table~\ref{tab:e2e} shows results at the default probe count, $u$ equal to the nearest integer to $\sqrt{t}$, that is, $u = 183$ for the
$t = 33{,}334$ lists of SIFT-1M and $u = 158$ for the $t = 25{,}000$ lists of Deep1B-1M. Both layouts have the
client send $B = 239$ (SIFT-1M) and $207$ (Deep1B-1M) selectors, so their traffic is identical. The server needs
49\% (SIFT-1M) and 44\% (Deep1B-1M) less computation per query with the coloring layout, mostly because the PIR
answer, its largest single cost, now reads every list once instead of about three times. The number of instructions
falls by 44\% and 43\%, which rules out any effect of differences in CPU clock frequency. Dropping lists from
buckets costs 3.8\% (SIFT-1M) and 3.2\% (Deep1B-1M) of recall in relative terms, as Section~\ref{sec:coloring}
anticipates. Latency is lower by 38\% and 33\%, being dominated by the time to retrieve the lists. The price is a
longer rebuild, which builds the kNN graph and then the coloring layout.

This comparison holds the number of probes $u$ fixed, yet the cuckoo layout retrieves all of these lists, whereas
the coloring layout discards those that collide. Figure~\ref{fig:tradeoff} shows how varying $u$ affects server
computation (top) and recall (bottom). At every value of $u$ the coloring layout needs less computation, at the
reduction in recall shown.

\begin{figure}[t]
  \includegraphics[width=\linewidth]{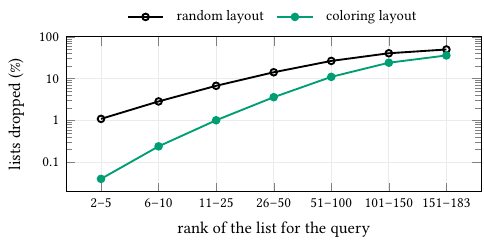}
  \caption{Lists dropped by rank.}
  \Description{Log-scale line plot of drop rate against rank bins for the random and kNN coloring layouts; kNN coloring is lower at every rank.}%
\label{fig:droprate}
\end{figure}

\paragraph{Layout analysis}
To assess the layout itself, Table~\ref{tab:ablation} gives plaintext simulation results with the same
$B = \epsilon u$ buckets as Table~\ref{tab:e2e}. Assigning lists to buckets at random, balanced but with no regard
to the centroids, drops about 30\% of all probed lists, nearly 2\texttimes{} as many as the coloring layout, and the
coloring layout recovers more than half of the recall that random assignment loses. Figure~\ref{fig:droprate} plots
the share of lists dropped at each true rank on SIFT-1M. Very few of the closest lists are dropped, and most dropped
lists are much farther away and unlikely to contain a true neighbor.

\begin{table}[t]
    \small
  \setlength{\tabcolsep}{4.5pt}
  \caption{Probed lists dropped per query.}%
\label{tab:ablation}
  \begin{tabular}{@{}lrrrr@{}}
    \toprule
    & \multicolumn{2}{c}{SIFT-1M} & \multicolumn{2}{c}{Deep1B-1M} \\
    \cmidrule(lr){2-3}\cmidrule(l){4-5}
    Layout & dropped (\%) & R@10 & dropped (\%) & R@10 \\
    \midrule
    no drops (ceiling)        & 0    & 0.928 & 0    & 0.935 \\
    random layout             & 29.9 & 0.844 & 29.8 & 0.858 \\
    coloring layout           & 16.6 & 0.890 & 15.6 & 0.903 \\
    \bottomrule
  \end{tabular}
\end{table}

\FloatBarrier{}
\section{Conclusion}

We have described the design of a cloud-native vector database that takes private nearest neighbor search beyond
standalone cryptographic protocols and into a practical deployment. Like other cloud databases, it separates storage
from compute, so a multi-tenant deployment can scale compute with the query load and storage with the data. Every tenant also gets the database experience expected in the cloud, with online ingest and index rebuilds that never interrupt search. The cryptographic protocol itself is bound by the server's CPU, and our contribution nearly halves the server's computation per query at a small cost in recall.

\bibliographystyle{ACM-Reference-Format}
\bibliography{references}

\end{document}